\documentclass[aps, prd, 10pt, notitlepage, superscriptaddress, nofootinbib,numbers,showpacs,showkeys,onecolumn,preprintnumbers]{revtex4-2}
\usepackage{graphicx,color}
\usepackage{amsmath}
\usepackage{amssymb}
\usepackage{amsfonts}
\usepackage{bm}
\usepackage{cancel}
\usepackage{slashed}
\usepackage{hyperref}

\usepackage{tikz}
\usepackage{subcaption}

\newcommand{\e}{\mathrm{e}}

\allowdisplaybreaks[4]
\allowdisplaybreaks[4]
\begin{document}

\preprint{KEK-TH-2899, KEK-Cosmo-0439}

\title{Squashed Black Hole with Scalar Hair}


\author{Shin'ichi~Nojiri}
\email{nojiri@nagoya-u.jp}



\affiliation{KEK Theory Center, Institute of Particle and Nuclear Studies, High Energy Accelerator Research Organization (KEK), Oho 1-1, Tsukuba, Ibaraki 305-0801, Japan}
\affiliation{Kobayashi-Maskawa Institute for the Origin of Particles and the Universe, Nagoya University, Nagoya 464-8602, Japan}

\author{Sergei~D.~Odintsov}
\email{odintsov@ice.csic.es} 
\affiliation{Institute of Space Sciences,
(ICE/CSIC-IEEC), Carrer de Can Magrans s/n, 08193 Barcelona, Spain}
\affiliation{Instituci\'o Catalana de Recerca i Estudis Avan\c{c}ats (ICREA),
Passeig Luis Companys, 23, 08010 Barcelona, Spain}






\begin{abstract}
We propose models that generate a black hole geometry with a horizon that has a general shape but is topologically homeomorphic to the two-dimensional sphere. 
The black hole also has scalar hair. 
We use the formulation of reconstruction, where we systematically construct a model, one of whose solutions is a given or assumed geometry, and use Einstein's gravity coupled with four scalar fields. 
The thermodynamics of the obtained black hole geometry is also investigated for the case that the spacetime is asymptotically Minkowski and static, but the horizon has a general shape. 
{ We also consider some exotic objects where curvature singularities appear as closed surfaces.}
We find that the temperature is obtained from the surface gravity as usual, and the entropy is proportional to the area of the black hole horizon as in the Bekenstein-Hawking entropy, but the area is different from that in spherically symmetric black holes. 
Therefore, the relation between the temperature and the entropy is modified. 
If we identify the Arnowitt-Deser-Misner (ADM) mass with the thermodynamic energy, we find an apparent violation of the first law of thermodynamics. 
The violation may occur due to the contributions from the scalar hair, or the contribution of thermodynamic work by scalar fields. 
\end{abstract}


\maketitle

\section{Introduction}\label{SecI}

Related to black hole physics, Jebsen–Birkhoff's theorem~\cite{Jebsen1921, Birkhoff1923} and no-hair theorem~\cite{Israel:1967wq, Carter:1971zc, Robinson:1975bv, Ruffini:1971bza, Bekenstein:1972ny, Bekenstein:1972ky} often play important roles. 

\ 

\noindent
The statement of Jebsen–Birkhoff's theorem could be, 

\ 

{\it Every sufficiently smooth, spherically symmetric solution of the four-dimensional vacuum Einstein equations is locally isometric to a region of the Schwarzschild spacetime.}

\ 

\noindent
and that of the no-hair theorem could be given as

\ 

{\it Under the standard assumptions of four-dimensional, asymptotically flat, stationary Einstein–Maxwell black-hole uniqueness theorems, including the requisite regularity, horizon and symmetry conditions, a black hole with a connected, non-degenerate event horizon is uniquely described by the Kerr–Newman solution.}

\ 

\noindent
or

\ 

{\it No-hair theorems refer to a collection of uniqueness and non-existence results showing that, under specified assumptions on the gravitational theory, matter content, symmetries, boundary conditions, and regularity, stationary black holes cannot possess certain independent external degrees of freedom.}

\ 

Almost all of these theorems apply to Einstein's gravity, but in modified gravity theories, they do not always apply. 
In \cite{Faraoni:2010rt}, the conditions under which Jebsen–Birkhoff's theorem holds have been discussed in the scalar-tensor theory and $F(R)$ gravity theory in both the metric formalism and the Palatini formalism. 
The problems in the Einstein frame and the Jordan frame for $F(R)$ gravity have been investigated in \cite{Capozziello:2011wg}. 
There have been active researches using the $F(R)$ gravity~\cite{Nojiri:2017ncd, Capozziello:2011et, Faraoni:2010pgm, Nojiri:2006ri, Nojiri:2010wj, Nojiri:2003ft, Capozziello:2005ku, Hwang:2001pu, Song:2006ej, Faulkner:2006ub, Olmo:2006eh, Sawicki:2007tf, Faraoni:2007yn, Carloni:2007yv, Nojiri:2007as, Deruelle:2007pt, Appleby:2008tv, Dunsby:2010wg, Oikonomou:2025qub,Trivedi:2023zlf}. 
The relations between the equations in the Lovelock gravity and Jebsen–Birkhoff's theorem have also been discussed in \cite{Deser:2005gr}. 

The no-hair theorem has been extended to the scalar-tensor theories~\cite{Hawking:1972qk, Bekenstein:1995un} and other gravity models. 
There have been, however, several exceptions found in Einstein's gravity coupled with the Yang-Mills field~\cite{Bizon:1990sr}, a complex massive scalar field~\cite{Herdeiro:2014goa}, and other models. 

We now consider the models that generate a horizon with no spherical symmetry or rotational symmetry. 
Such solutions of the spacetime have been found in the case that the Maxwell field is included~\cite{Herdeiro:2016plq, Herdeiro:2018wub} and for the case that there is a rotation but there is no rotational symmetry~\cite{Dias:2015rxy}. 
For the review, see \cite{Herdeiro:2020saw}. 
In this paper, using the hair of four scalar fields, we construct a model with a black hole solution whose horizon has a general shape with/without symmetry, but is topologically homeomorphic to the two-dimensional sphere.  
{ Some exotic objects are also considered. The geometry includes closed surfaces where curvatures become singular. }

In order to construct models, we use the formulations in reconstruction, where we systematically construct a model, one of whose solutions is a given or assumed geometry. 
The reconstruction of spherically symmetric spacetimes has been investigated in \cite{Nojiri:2020blr} using two scalar fields and in \cite{Nashed:2021cfs} in the framework of scalar-- Einstein-- Gauss-Bonnet gravity. 
In these models, however, ghosts appear, which indicates that the models are physically inconsistent. 
The kinetic energy of the ghosts is unbounded below as a classical theory, and therefore the system becomes unstable.
As a quantum theory, the ghosts generate negative probability, as in the Faddeev-Popov ghosts in gauge theories~\cite{Kugo:1979gm}, which conflict with the Copenhagen interpretation of the quantum theory.
It has been shown, however, that the ghosts can be eliminated by using constraints given by the Lagrange multiplier fields~\cite{Nojiri:2023dvf, Nojiri:2023zlp}. 
The two-scalar model is generalized to the model with four scalar fields \cite{Nashed:2024jqw} (see also \cite{Katsuragawa:2024bwm}). 
This four-scalar model can realize any given geometry, even if it is time-dependent, not spherically symmetric, and anisotropic. 

We also investigate the thermodynamics of the obtained black hole geometry. 
We consider the case that although the horizon has a general shape, the spacetime is asymptotically Minkowski spacetime and static. 
Because the spacetime is static, the Killing vector corresponding to the time translation exists, and therefore we can obtain the temperature from the surface gravity~\cite{Bardeen:1973gs, Hawking:1974rv, Hawking:1975vcx, Gibbons:1976ue}. 
Because the gravity sector in the models of this paper is Einstein gravity, Wald's formula~\cite{Wald:1993nt, Iyer:1994ys} for the entropy applies, even though the scalar fields couple to gravity. 
Then the obtained entropy is proportional to the area of the black hole horizon as in the Bekenstein-Hawking entropy~\cite{Bekenstein:1973ur, Hawking:1975vcx}. 
The area is, however, different from that in spherically symmetric black holes, which modifies the relation between the temperature and the entropy. 
Because we are considering sufficiently asymptotic Minkowski spacetime, the Arnowitt-Deser-Misner (ADM) mass~\cite{Arnowitt:1962hi} is the standard one. 
If we identify the thermodynamic energy $E$ with the obtained ADM mass, we find an apparent violation of the first law of thermodynamics. 
The violation may occur due to the contributions from the scalar hair as in \cite{Nojiri:2020blr}, or the contribution of thermodynamic work by scalar fields.

\section{Four-scalar reconstruction}\label{SecII}

We now review the four-scalar model based on \cite{Nashed:2024jqw, Katsuragawa:2024bwm}. 

The action of the model includes four scalar fields $\phi^{a}$, 
\begin{align}
\label{Eq. acg1}
S =&\, S_\mathrm{gravity} + S_\phi + S_\lambda \, , \\
\label{Eq. acg2}
S_\phi \equiv&\, \int d^4x \sqrt{-g} \left( \frac{1}{2} \sum_{a,b = 0,1,2,3} A_{ab} \left( \phi \right) g^{\mu\nu} \partial_\mu \phi^{a} \partial_\nu \phi^{b} - V\left( \phi \right) \right) \, , \\
\label{Eq. acg3}
S_\lambda \equiv&\, \int d^4x \sqrt{-g} \sum_{a=0,1,2,3} \lambda^{a} \left( \frac{1}{g^{aa}\left( x = \phi \right)} g^{\mu\nu} \left( x\right) \partial_\mu \phi^{a} \partial_\nu \phi^{a} - 1 \right) \, .
\end{align}
We use the Roman index ($a, b,\cdots = 0,1,2,3$) for the scalar fields. 
As we will see later, it corresponds to the index in the internal space of the non-linear $\sigma$ model. 
$S_\mathrm{gravity}$ represents the action of the arbitrary gravity theory. 
We call $A_{ab} \left(\phi \right)$ kinetic coefficients, and we also include the potential $V\left( \phi \right)$. 
The kinetic coefficients and the potential are functions of the scalar fields $\phi^a$.
In Eq.~\eqref{Eq. acg3}, $\lambda^a$ are Lagrange multiplier fields, which give the following constraints,
\begin{align}
\label{Eq: cnstrnt1}
0 = \frac{1}{g^{aa} \left( x = \phi \right)} g^{\mu\nu} \left( x \right) \partial_\mu \phi^{a} \partial_\nu \phi^{a} - 1 \, .
\end{align}
These constraints { may} eliminate ghosts, as we show later.

By the variation of the action~\eqref{Eq. acg1} with respect to the metric $g_{\mu\nu}$, we obtain the equations corresponding to the Einstein equation, 
\begin{align}
\label{Eq: Eqs1}
\begin{split}
{ -}\mathcal{G}_{\mu\nu} 
=&\, \frac{1}{2} g_{\mu\nu} \left( \frac{1}{2} \sum_{a, b=0,1,2,3} A_{ab} \left(\phi \right) g^{\xi\eta} \partial_\xi \phi^{a} \partial_\eta \phi^{b} - V\left( \phi \right) \right) \\
&\, - \frac{1}{2} \sum_{a,b=0,1,2,3} A_{ab} \left(\phi \right) \partial_\mu \phi^{a} \partial_\nu \phi^{b} 
 - \sum_{a=0,1,2,3} \frac{\lambda^{a}}{g^{aa} \left( x = \phi \right)} \partial_\mu \phi^{a} \partial_\nu \phi^{a} \, .
\end{split} 
\end{align}
Here, we used the constraint equations in Eq.~\eqref{Eq: cnstrnt1},
and $\mathcal{G}_{\mu\nu}$ is defined by the variation of the action $S_\mathrm{gravity}$ of the gravity sector: 
\begin{align}
\label{mathcalG}
\mathcal{G}^{\mu\nu} \equiv \frac{1}{\sqrt{-g}} \frac{\delta S_\mathrm{gravity}}{\delta g_{\mu\nu}} \, .
\end{align}

If we employ the Einstein-Hilbert action
\begin{align}
\label{Einstein}
S_\mathrm{gravity} =  \frac{1}{2\kappa^2} \int d^4 x \sqrt{-g} R \, ,
\end{align}
$\mathcal{G}_{\mu\nu}$ is, of course, given by the Einstein tensor, 
\begin{align}
\label{Eq: GR case}
\mathcal{G}_{\mu\nu} = - \frac{1}{2\kappa^2} G_{\mu\nu} \, .
\end{align}
We may also include the contribution of matter by replacing the $\mathcal{G}^{\mu\nu}$ with 
\begin{align}
\label{mathcalGmatter}
\mathcal{G}^{\mu\nu} \equiv&\, \frac{1}{\sqrt{-g}} \frac{\delta S_\mathrm{gravity}}{\delta g_{\mu\nu}} + \frac{1}{\sqrt{-g}} \frac{\delta S_\mathrm{matter}}{\delta g_{\mu\nu}} 
= \frac{1}{\sqrt{-g}} \frac{\delta S_\mathrm{gravity}}{\delta g_{\mu\nu}} + \frac{1}{2} T^{\mu\nu} \, .
\end{align}
We should note that the first term is written in terms of the coordinates for a given spacetime metric.
If we find the coordinate dependence of $T^{\mu\nu}$ by solving the conservation law and field equation of the matter, the second term and thus the whole $\mathcal{G}^{\mu\nu}$ are written using the coordinates. 
In the case of Einstein's gravity, Eq.~\eqref{Eq: GR case} is rewritten as, 
\begin{align}
\label{Einstein_tensor_matter}
\mathcal{G}_{\mu\nu} = - \frac{1}{2\kappa^2} G_{\mu\nu} + \frac{1}{2} T_{\mu\nu} \, .
\end{align}

By multiplying Eq.~\eqref{Eq: Eqs1} with the metric $g^{\mu\nu}$, we find
\begin{align}
\label{Eqs2}
g^{\mu\nu} \mathcal{G}_{\mu\nu} =&\, \frac{1}{2} \sum_{a,b=0,1,2,3} A_{ab} \left(\phi \right) g^{\xi\eta} \partial_\xi \phi^{a} \partial_\eta \phi^{b} 
 - 2 V\left( \phi \right) - \sum_{a=0,1,2,3} \lambda^{a} \, .
\end{align}
Here, we have again used Eq.~\eqref{Eq: cnstrnt1}. 
Substituting Eq.~\eqref{Eqs2} into Eq.~\eqref{Eq: Eqs1}, we also obtain 
\begin{align}
\label{Eqs3}
\sum_{a,b=0,1,2,3} A_{ab} \left(\phi\right) \partial_\mu \phi^{a} \partial_\nu \phi^{b} =&\, - 2 \mathcal{G}_{\mu\nu} 
+ g_{\mu\nu} \left\{ V\left( \phi \right) + \sum_{a=0,1,2,3} \lambda^{a} + g^{\rho\sigma} \mathcal{G}_{\rho\sigma} \right\} \nonumber \\
&\, - 2 \sum_{a=0,1,2,3} \frac{\lambda^{a}}{g^{aa}\left( x = \phi \right)} \partial_\mu \phi^{a} \partial_\nu \phi^{a} \, .
\end{align}
We now identify the four scalar fields as the spacetime coordinates $\phi^{a}=x^a$, which is actually consistent with the constraints in Eq.~\eqref{Eq: cnstrnt1}.
Then, we can rewrite Eq.~\eqref{Eqs3} as follows, 
\begin{align}
\label{Eqs4}
A_{\mu\nu} \left(\phi \right) = - 2 \mathcal{G}_{\mu\nu} + g_{\mu\nu} \left\{ V\left( \phi \right) + \sum_{a=0,1,2,3} \lambda^{a} + g^{\rho\sigma} \mathcal{G}_{\rho\sigma} \right\}
 - 2 \sum_{a=0,1,2,3} \frac{\lambda^{a}}{g^{aa}\left( x = \phi \right)} \delta_{\mu}^{a} \delta_{\nu}^{a} \, .
\end{align}
We may consider the solution for $\lambda^{a} =0$.
And then, an arbitrary geometry written by $g_{\mu\nu}$ and arbitrary function $ V\left( \phi = x \right)$ can be realized by choosing $A_{\mu\nu} \left(\phi \right)$ as 
\begin{align}
\label{Eqs5}
A_{\mu\nu} \left(\phi \right) = - 2 \mathcal{G}_{\mu\nu} \left( x = \phi \right) + g_{\mu\nu} \left( x = \phi \right) 
\left\{ V\left( \phi \right) + g^{\rho\sigma} \left( x = \phi \right) \mathcal{G}_{\rho\sigma} \left( x = \phi \right) \right\} \, .
\end{align}
Because the potential $V\left( \phi \right)$ is arbitrary, we hereafter choose $V\left( \phi \right)=0$.
Then we obtain a non-linear $\sigma$ model, whose target metric is given by $A_{\mu\nu} \left(\phi \right)$. 

We remark on several features of $A_{ab}$.
$S_{\phi}$ can be regarded to describe a nonlinear $\sigma$ model when $V\left( \phi \right)=0$.
A similar structure related to the four scalar fields and internal space can also be found in modified gravity theories~\cite{Hinterbichler:2011tt, Hu:2023gui}.
If $A_{ab}=0$ for a given $a$ and arbitrary $b$, and the other nonvanishing components do not depend on $\phi^a$ for the given $a$, we may drop the scalar field $\phi^a$. 
For instance, under spherical symmetry, there is no dependence on the angular coordinates $\phi^2 = \theta$ and $\phi^3 = \varphi$.
Thus, we can drop two of the four scalar fields, and the two-scalar-field theory works for spherically symmetric spacetimes~\cite{Nojiri:2020blr}. 

If we do not include $S_\lambda$ in Eq.~\eqref{Eq. acg1}, ghosts appear if any eigenvalue of $A_{ab} \left(\phi \right)$ becomes negative.
We now check if the constraints in Eq.~\eqref{Eq: cnstrnt1} derived from $S_\lambda$ can eliminate the ghosts.
For this purpose, we consider the perturbation 
\begin{align}
\label{pert1}
\phi^a = x^a + \delta\phi^a \, .
\end{align}
For the perturbation $\delta\phi^{ a}$, the constraints in Eq.~\eqref{Eq: cnstrnt1} give
\begin{align}
\label{pert2}
0 = 2 g^{a\nu} \partial_\nu \delta \phi^a - \sum_b \delta \phi^b \partial_b g^{aa}(x) \, .
\end{align}
Here, we have not summed the equations with respect to $a$. 
For a spacelike coordinate $x^a$, if we impose $\delta\phi^a=0$ when $\left| x^a \right|\to \infty$, and for a timelike coordinate $x^a$, if we impose $\delta\phi^a=0$ as an initial condition, we always find $\delta\phi^a=0$. 
Therefore, $\delta\phi^a$ does not propagate, and the ghosts { could} not appear.

{ 
The boundary condition or the initial condition above is, however, not enough to show the full stability of the solutions.  
In the case of mimetic gravity, the constraints similar to \eqref{Eq: cnstrnt1} are used. 
The Hamiltonian analyses of mimetic gravity in \cite{Ganz:2018mqi} show that when the Lagrange multiplier field is positive by an initial condition, the Hamiltonian is always positive and instability could not appear. 
Furthermore, it has been shown that if the Lagrange multiplier fields vanish, there is no propagating mode, as in the model in this paper, although this does not always mean stability. 
Therefore, further investigation of the stability in the model in this paper could be reserved for future work. 
}

In the case of Einstein's gravity, Eq.~\eqref{Eqs5} has the following form, 
\begin{align}
\label{Eqs5B}
A_{\mu\nu} \left(\phi \right)  = \frac{1}{\kappa^2} G_{\mu\nu} \left( x = \phi \right) - \frac{1}{2\kappa^2} g_{\mu\nu} \left( x = \phi \right) 
g^{\rho\sigma} \left( x = \phi \right) G_{\rho\sigma} \left( x = \phi \right) 
= \frac{1}{\kappa^2} R_{\mu\nu} \left( x = \phi \right) \, .
\end{align}
It is now clear that $A_{\mu\nu} \left(\phi \right)$ is given by the Ricci tensor $R_{\mu\nu}$ where the coordinates are identified with the scalar fields $x^{\mu} = \phi^{\mu}$. 
Moreover, including matter content in terms of the energy-momentum tensor as in Eq.~\eqref{Einstein_tensor_matter}, we find
\begin{align}
\label{Eq: Eqs5B_matter}
A_{\mu\nu} \left(\phi \right) =&\, \frac{1}{\kappa^2} R_{\mu\nu} \left( x = \phi \right) 
    - T_{\mu\nu} \left( x = \phi \right)  + \frac{1}{2}g_{\mu\nu} \left( x = \phi \right)  T \left( x = \phi \right) \, ,
\end{align}
where $T$ represents the trace of the energy-momentum tensor
\begin{align}
T \equiv g^{\mu\nu} T_{\mu\nu} \, .
\end{align}
Equation~\eqref{Eq: Eqs5B_matter} can be interpreted as $A_{\mu\nu}(\phi)$, which is composed of the four scalar fields, complementing the Einstein equation for any metric $g_{\mu\nu}$ and matter $T_{\mu\nu}$. 
Therefore, with an appropriate choice of $A^{\mu\nu}(\phi)$, the model described by Eq.~\eqref{Eq. acg1} allows us to reconstruct the gravitational theories that realize the desired geometry.
We note that it is straightforward to extend this reconstruction method to the case in $ D$-dimensional spacetime with $D$ scalar fields. 

As we saw, due to the constraints~\eqref{Eq: cnstrnt1}, the scalar fields do not propagate. 
Although the scalar fields mimic the fluid in terms of energy density and pressure, they are not associated with sound. 
Therefore, even if any energy condition is violated, there is no instability related to the scalar fields. 
We should also note that if the assumed geometry is asymptotically flat, any solution of Einstein's gravity is the solution of this model because the existence of the asymptotically flat solution implies that the flat spacetime is a stable point for the scalar fields, and therefore we may consider the solutions where the scalar fields remain at the stable point.

\section{Spherically non-symmetric black hole with four scalar hair}\label{SecIII}

By using the four-scalar model, we construct a model that admits a black hole geometry where the shape of the horizon may be different from a sphere but more complicated. 

We now assume the spacetime metric has the following form:
\begin{align}
\label{GBiv}
ds^2 = - \e^{2\nu (r)} dt^2 + \e^{2\lambda (r)} dr^2 
+ r^2 \sum_{i,j=1,2} \tilde g_{ij} dx^i dx^j\ .
\end{align}
Here $\tilde g_{ij}$ is the metric of a general two-dimensional surface, which is a manifold topologically homeomorphic to the two-dimensional sphere.  
Here $\tilde R_{ij}$ is the Ricci curvature given by $\tilde g_{ij}$. 
In two dimensions, the Ricci tensor and the Riemann tensor $\tilde R_{ij}$ can be written using the scalar curvature $\tilde R$ and the metric $\tilde g_{ij}$, 
\begin{align}
\label{2dcrvtr}
\tilde R_{ij} = \frac{1}{2} \tilde R \tilde g_{ij}\, , \quad 
\tilde R_{ijkl} = \frac{1}{2} \tilde R \left( \tilde g_{ik} \tilde g_{jl} - \tilde g_{il} \tilde g_{jk} \right) \, .
\end{align}

\noindent
For the metric (\ref{GBiv}), the non-vanishing  { connections} and curvatures are\footnote{
We use the following conventions,
\begin{align}
R=&\, g^{\mu\nu}R_{\mu\nu} \, , \quad R_{\mu\nu} =  R^\lambda_{\ \mu\lambda\nu} \, , \quad 
R^\lambda_{\ \mu\rho\nu} = -\Gamma^\lambda_{\mu\rho,\nu} + \Gamma^\lambda_{\mu\nu,\rho} - \Gamma^\eta_{\mu\rho}\Gamma^\lambda_{\nu\eta} 
+ \Gamma^\eta_{\mu\nu}\Gamma^\lambda_{\rho\eta} \, , \nonumber \\
\Gamma^\eta_{\mu\lambda}=&\, \frac{1}{2}g^{\eta\nu}\left(g_{\mu\nu,\lambda} + g_{\lambda\nu,\mu} - g_{\mu\lambda,\nu} \right)\, . \nonumber 
\end{align}
} 
\begin{align}
\label{GBv0}
& \Gamma^r_{tt}=\e^{-2\lambda + 2\nu}\nu' \, ,\quad \Gamma^t_{tr}=\Gamma^t_{rt}=\nu'\, ,\quad 
\Gamma^r_{rr}=\lambda'\, ,\quad \Gamma^i_{jk}=\tilde \Gamma^i_{jk}\, ,\nonumber \\
&\Gamma^r_{ij}=-\e^{-2\lambda}r\tilde g_{ij}\, ,\quad 
\Gamma^i_{rj}=\Gamma^i_{jr}=\frac{1}{r}\delta^i_{\ j}\, , \quad 
\mbox{other components}=0\, .
\end{align}
\begin{align}
\label{GBv}
R_{rtrt}=&\, \e^{2\nu}\left\{\nu'' + \left(\nu' - \lambda'\right) \nu'\right\} \, ,\quad 
R_{titj}= r\nu'\e^{2(\nu - \lambda)} \tilde g_{ij} \, ,\quad 
R_{rirj}= r\lambda' \tilde g_{ij} \, ,\nonumber \\
R_{ijkl}=&\, \left( 
{ \frac{\tilde R}{2}} 
- \e^{-2\lambda}\right) r^2
\left(\tilde g_{ik} \tilde g_{jl} - \tilde g_{il} \tilde g_{jk} \right)\, ,\nonumber \\
R_{tt}=&\, \e^{2\left(\nu - \lambda\right)} \left\{
\nu'' + \left(\nu' - \lambda'\right)\nu' 
+ \frac{2 \nu'}{r }\right\} \, ,\quad 
R_{rr}= - \left\{ \nu'' + \left(\nu' - \lambda'\right)\nu' 
\right\} + \frac{2 \lambda'}{r} \, ,\nonumber \\
R_{ij}=&\, \left[ { \frac{\tilde R}{2}} 
+ \left\{ - 1 - r \left(\nu' - 
\lambda' \right)\right\}\e^{-2\lambda}\right]
\tilde g_{ij}\, , \nonumber \\
R=&\, \e^{-2\lambda}\left[ - 2\nu'' - 2\left(\nu' - \lambda'\right)\nu' - \frac{4\left(\nu' - \lambda'\right)}{r} + \frac{2 \tilde R \e^{2\lambda} - 2}{r^2}\right] \, .
\end{align}
In (\ref{GBv}), we denote the derivative with respect to $r$ by ``$'$''. 

If we consider the case similar to the Schwarzschild black hole, 
\begin{align}
\label{Schwrzscld}
\e^{2\nu}=\e^{-2\lambda} = 1 - \frac{2M}{r} \, , 
\end{align}
the scalar {combinations} of the curvature like $R$, $R_{\mu\nu} R^{\mu\nu}$, and $R_{\mu\nu\rho\sigma} R^{\mu\nu\rho\sigma}$ are finite at the horizon $r=2M$, which does not depend on $\tilde R$ and therefore the choice of $\tilde g_{ij}$. 
Therefore, several kinds of shapes of the horizon can appear. 
We now discuss what kinds of the metric $\tilde g_{ ij}$ can be possible. 

In the case of \eqref{Schwrzscld}, we have, 
\begin{align}
\label{nulambdad}
\nu' = - \lambda' = \frac{\frac{M}{r^2}}{1 - \frac{2M}{r}}\, , \quad 
\nu'' = - \lambda'' = \frac{- \frac{2M}{r^3}\left(1 - \frac{2M}{r}\right) - \frac{2M^2}{r^4}}{\left(1 - \frac{2M}{r}\right)^2} 
= - \frac{\frac{2M}{r^3}\left(1 - \frac{M}{r}\right)}{\left(1 - \frac{2M}{r}\right)^2} 
\end{align}
and therefore
\begin{align}
\label{Schtypcrvtr}
R_{tt}=&\, R_{rr}= 0\, , \quad R_{ij}
= \left[ { \frac{\tilde R}{2}}
+ \left\{ - 1 - 2 r \frac{\frac{M}{r^2}}{1 - \frac{2M}{r}} \right\} \left( 1 - \frac{2M}{r}  \right) \right] \tilde g_{ij}
= \left( { \frac{\tilde R}{2}}
 - 1 \right) \tilde g_{ij}
\, , \nonumber \\
\end{align}
Therefore, Eq.~\ref{Eqs5B} tells us that $A_{tt}=A_{rr}=0$. 
The two scalar fields corresponding to $t$ and $r$ do not have kinetic terms in \eqref{Eq. acg2} besides the constraint terms in \eqref{Eq. acg3}. 

As is well known, in two dimensions, we can choose the conformal gauge of the metric; that is, by using coordinates $(X, Y)$, the metric can have the following form, 
\begin{align}
\label{cfmlgg}
d{\tilde s}^2 \equiv \sum_{i,j=1,2} {\tilde g}_{ij} dx^i dx^j = \Theta(X,Y) \left( dX^2 + dY^2 \right)\, .
\end{align}
Here $\Theta(X,Y)$ is a function of $X$ and $Y$. 
Especially, in the case of the two-dimensional sphere with a unit radius, 
\begin{align}
\label{S2mtrc}
d{\tilde s}^2 = d\theta^2 + \sin^2\theta d\varphi^2 \, ,
\end{align}
where we use the polar coordinates $(\theta,{ \varphi})$, if we define,
\begin{align}
\label{XYthtph}
X = \tan\frac{\theta}{2} \cos{ \varphi} \, , \quad 
Y = \tan\frac{\theta}{2} \sin{ \varphi} \, , 
\end{align}
we obtain 
\begin{align}
\label{S2mtrc2}
d{\tilde s}^2 = \frac{4}{\left( 1 + X^2 + Y^2 \right)^2} \left( dX^2 + dY^2 \right)\, ,
\end{align}
which is nothing but the coordinates in the Riemann sphere. 
Further, by choosing the polar coordinates $(\rho,{ \varphi})$ on the { plane}, 
\begin{align}
\label{pcp}
X = \rho \cos{ \varphi}\, , \quad Y= \rho \sin{ \varphi}\, ,
\end{align}
we obtain 
\begin{align}
\label{S2mtrc3}
d{\tilde s}^2 = \Xi_0 \left( \rho, \varphi \right) \left( d\rho^2 + \rho^2 d\varphi^2 \right) \, , \quad \Xi_0 \left( \rho, \varphi \right) \equiv \frac{4}{\left( 1 + \rho^2 \right)^2} \, .
\end{align}
Then, by modifying the metric in \eqref{S2mtrc3}, we give the general metric of the closed two-dimensional surface which is topologically homeomorphic to the two-dimensional sphere. 

The general metric of the closed two-dimensional surface which is topologically homeomorphic to the two-dimensional sphere has the following form, 
\begin{align}
\label{S2mtrc4}
d{\tilde s}^2 = \Xi \left( \rho, \varphi \right) \left( d\rho^2 + \rho^2 d\varphi^2 \right) \, .
\end{align}
Here $\Xi \left( \rho, \varphi \right)$ is a smooth and non-negative function of $\rho$ and ${ \varphi}$ and satisfies the following conditions, 
\begin{itemize}
\item $\Xi \left( \rho, \varphi \right)$ is a periodic function of ${ \varphi}$ with a period $2{ \pi}$. 
\item When $\rho\to \infty$, $\Xi \left( \rho, \varphi \right)$ is a smooth function of $\eta \equiv \frac{1}{\rho}$ and behaves as $\Xi \left( \rho, \varphi \right)\sim \frac{C}{\rho^4}$. 
Here $C$ is a positive constant and does not depend on ${ \varphi}$. 
Due to this condition, we can regard $\rho\to \infty$ as a single point as in the case of the Riemann sphere. 
{
In fact, if we define $\tilde\rho = \frac{1}{\rho}$, Eq.~\eqref{S2mtrc4} gives $d{\tilde s}^2 \sim \frac{C}{\rho^4}\left( d\rho^2 + \rho^2 d\varphi^2 \right) = C \left( d{\tilde\rho}^2 + {\tilde \rho}^2 d\varphi^2 \right)$ which tells that the region arround $\rho=\infty$ or $\tilde\rho=0$ is asymptotically plain as the definition of the manifold requires. 
}
\item When $\rho \to 0$, $\Xi \left( \rho, \varphi \right)$ goes to a positive (non-vanishing) constant which does not depend on ${ \varphi}$. 
This condition avoids the conical singularity at $\rho=0$. 
\end{itemize}
Using \eqref{S2mtrc4}, we can construct a black hole spacetime where the horizon is a general closed surface. 

Eq.~\eqref{S2mtrc3} gives the following connections and curvatures, 

\begin{align}
\label{twocnnctns}
\tilde\Gamma^\rho_{\rho\rho} =&\, \frac{\partial_\rho \Xi \left( \rho, \varphi \right)}{2\Xi \left( \rho, \varphi \right)} \, , \quad 
\tilde\Gamma^\rho_{\rho{ \varphi}} = \tilde\Gamma^\rho_{{ \varphi}\rho} = \frac{\partial_{ \varphi} \Xi \left( \rho, \varphi \right)}{2\Xi \left( \rho, \varphi \right)} \, , \quad 
\tilde\Gamma^{ \varphi}_{\rho\rho} = - \frac{\partial_{ \varphi} \Xi \left( \rho, \varphi \right)}{2\rho^2 \Xi \left( \rho, \varphi \right)} \, , \nonumber \\
\tilde\Gamma^{ \varphi}_{{ \varphi}\rho} =&\, \tilde\Gamma^{ \varphi}_{\rho{ \varphi}} 
= \frac{\rho^2 \partial_\rho \Xi \left( \rho, \varphi \right) + 2\rho \Xi \left( \rho, \varphi \right)}{2\rho^2 \Xi \left( \rho, \varphi \right)} \, , \quad 
\tilde\Gamma^\rho_{{ \varphi}{ \varphi}} = - \frac{\rho^2 \partial_\rho \Xi \left( \rho, \varphi \right) + 2\rho \Xi \left( \rho, \varphi \right)}{2 \Xi \left( \rho, \varphi \right)} \, , \nonumber \\
\tilde\Gamma^{ \varphi}_{{ \varphi}{ \varphi}} =&\, \frac{\partial_{ \varphi} \Xi \left( \rho, \varphi \right)}{2\Xi \left( \rho, \varphi \right)} \, , \\
\label{twocrvtrs}
\tilde R_{ij} =&\, \frac{1}{2} \tilde R \tilde g_{ij}\, , \quad 
\tilde R_{ijkl} = \frac{1}{2} \tilde R \left( \tilde g_{ik} \tilde g_{jl} - \tilde g_{il} \tilde g_{jk} \right) \, , \nonumber \\
\tilde R \left( \rho, \varphi \right) 
=&\, - \frac{\partial_\rho^2 \Xi \left( \rho, \varphi \right)}{\Xi \left( \rho, \varphi \right)^2} 
+ \frac{\left(\partial_\rho \Xi \left( \rho, \varphi \right)\right)^2}{\Xi \left( \rho, \varphi \right)^3} 
{  - \frac{\partial_\rho \Xi \left( \rho, \varphi \right)}{\rho \Xi \left( \rho, \varphi \right)^2} }
 - \frac{\partial_{ \varphi}^2 \Xi \left( \rho, \varphi \right)}{\rho^2 \Xi \left( \rho, \varphi \right)^2} 
+ \frac{\left(\partial_{ \varphi} \Xi \left( \rho, \varphi \right)\right)^2}{\rho^2\Xi \left( \rho, \varphi \right)^3} \, .
\end{align}
By using the above expression, we can construct a model whose geometry of the horizon is given by \eqref{S2mtrc3}. 

We now consider the properties of the black hole whose geometry is given by combining \eqref{GBiv} with \eqref{Schwrzscld} and \eqref{S2mtrc4} as follows, 
\begin{align}
\label{Schg}
ds^2 = - \left( 1 - \frac{2M}{r} \right) dt^2 + \frac{dr^2}{1 - \frac{2M}{r}} + r^2 \Xi \left( \rho, \varphi \right) \left( d\rho^2 + \rho^2 d\varphi^2 \right) \, .
\end{align}
We should note that the spacetime is asymptotically flat in the sense that all the curvature invariants vanish when $r\to +\infty$ as $R\sim \mathcal{O}\left( r^{-2} \right)$, 
$R_{\mu\nu} R^{\mu\nu} \sim \mathcal{O} \left( r^{-4} \right)$, and $R_{\mu\nu\rho\sigma} R^{\mu\nu\rho\sigma} \sim \mathcal{O} \left( r^{-4} \right)$. 
The area $A(r)$ of the surface with a constant $r$ is given by 
\begin{align}
\label{Area}
A(r) = r^2 A^\mathrm{(2d)} \, , \quad 
A^\mathrm{(2d)} \equiv \int_0^\infty d\rho \int_0^{2\pi} d\varphi \Xi \left( \rho, \varphi \right) \rho \, .
\end{align}
We should note that $A^\mathrm{(2d)}$ is not always $4\pi$. 
Then although the spacetime is asymptotically flat, there is a deficit angle (or excess angle) at infinity. 
Even if $A^\mathrm{(2d)}=4\pi$, if $\Xi \left( \rho, \varphi \right)$ is not given by \eqref{S2mtrc3}, the spacetime is not asymptotically Minkowski space. 
To avoid this problem, we may assume $\Xi$ is also depend on $r$, $\Xi=\Xi \left( r, \rho, \varphi \right)$ and we assume 
\begin{align}
\label{asymptXi}
\Xi \left( r, \rho, \varphi \right) \stackrel{r\to \infty}{\longrightarrow} \Xi_0 \left( \rho, \varphi \right) = \frac{4}{\left( 1 + \rho^2 \right)^2} { + \mathcal{O}\left(r^{-2}\right)}\, , 
\end{align}
and instead of \eqref{Schg}, we may consider the metric given by 
\begin{align}
\label{SchgG}
ds^2 = - \left( 1 - \frac{2M}{r} \right) dt^2 + \frac{dr^2}{1 - \frac{2M}{r}} + r^2 \Xi \left( r, \rho, \varphi \right) \left( d\rho^2 + \rho^2 d\varphi^2 \right) \, .
\end{align}
Then the spacetime is asymptotically Minkowski spacetime, and the area $A(r)$ of the surface with a constant $r$ is modified from \eqref{Area} as follows, 
\begin{align}
\label{AreaG}
A(r) = r^2 A^\mathrm{(2d)} (r) \, , \quad 
A^\mathrm{(2d)} (r) \equiv \int_0^\infty d\rho \int_0^{2\pi} d\varphi \Xi \left( r, \rho, \varphi \right) \rho \, .
\end{align}
For the finite $r$, $A^\mathrm{(2d)}(r)$ is not always $4\pi$ but $A^\mathrm{(2d)}(r) \stackrel{r\to \infty}{\longrightarrow} 4\pi$. 

\subsection{Examples}

An example, we consider the following $\Xi \left( \rho, \varphi \right)$ in the spacetime whose metric is given by \eqref{Schg}, 
\begin{align}
\label{exXi1}
\Xi \left( \rho, \varphi \right) = \frac{4}{1 + 2\rho^2 \sin^2 \varphi + \rho^4} \, .
\end{align}
Then because 
\begin{align}
\label{exXi1ddd}
\partial_\rho \Xi \left( \rho, \varphi \right) =&\, { -} \frac{16 \left( \rho \sin^2 \varphi + \rho^3 \right)}{\left(1 + 2\rho^2 \sin^2 \varphi + \rho^4\right)^2 } \, , \nonumber \\
\partial_\rho^2 \Xi \left( \rho, \varphi \right) 
=&\, { -} \frac{16 \left\{ \sin^2 \varphi + 3 \rho^2 - 6 \rho^2 \sin^4 \varphi - 9 \rho^4 \sin^2 \varphi - 5 \rho^6 \right\}}{\left(1 + 2\rho^2 \sin^2 \varphi + \rho^4\right)^3} \, , \nonumber \\
\partial_{ \varphi} \Xi \left( \rho, \varphi \right) =&\, { -} \frac{16 \rho^2 \sin \varphi \cos \varphi}{\left(1 + 2\rho^2 \sin^2 \varphi + \rho^4\right)^2 } \, , \nonumber \\
\partial_\varphi^2 \Xi \left( \rho, \varphi \right) 
=&\, { -} \frac{16 \rho^2 \left( 1 - 2\sin^2 \varphi - 6 \rho^2 \sin^2 \varphi + 4 \rho^2 \sin^4 \varphi + \rho^4 - 2 \rho^4 \sin^2 \varphi  \right)}
{\left(1 + 2\rho^2 \sin^2 \varphi + \rho^4\right)^3 } \, .
\end{align}
we find 
\begin{align}
\label{tldR2}
\tilde R \left( \rho, \varphi \right) = { \frac{1 + \left( 4 - 2 \sin^2 \varphi \right) \rho^2 + \rho^4 }{1 + 2\rho^2 \sin^2 \varphi + \rho^4}} \, .
\end{align}
Because the Ricci tensor is given by \eqref{Schtypcrvtr}, by using \eqref{Eqs5B}, if we consider the model, 
\begin{align}
\label{Eq. acg1ex}
S =&\, \frac{1}{2\kappa^2} \int d^4 x \sqrt{-g} R + S_\phi + S_\lambda \, , \nonumber \\
S_\phi \equiv&\, \frac{1}{2\kappa^2} \int d^4x \sqrt{-g} \frac{{ 4} \left( \tilde R \left( \rho=\phi^\rho, \varphi=\phi^\varphi \right) - 1 \right)} 
{\left( 1 + 2\left(\phi^\rho\right)^2 \sin^2 \phi^\varphi + \left(\phi^\rho\right)^4 \right)} g^{\mu\nu} \left( \partial_\mu \phi^\rho \partial_\nu \phi^\rho 
+ { {\phi^\rho}^2} \partial_\mu \phi^\varphi \partial_\nu \phi^\varphi \right) \, , \nonumber \\
S_\lambda \equiv&\, \int d^4x \sqrt{-g} \left\{ \lambda^t \left[ - \left( 1 - \frac{2M}{\phi^r} \right) g^{\mu\nu} \partial_\mu \phi^t \partial_\nu \phi^t - 1 \right] 
\right. \nonumber \\
&\, + \lambda^r \left[ \left( 1 - \frac{2M}{\phi^r} \right)^{-1} g^{\mu\nu} \partial_\mu \phi^r \partial_\nu \phi^r - 1 \right] 
+ \lambda^\rho \left[ - \frac{4\left(\phi^r\right)^2 g^{\mu\nu} \partial_\mu \phi^\rho \partial_\nu \phi^\rho}{\left( 1 + 2\left(\phi^\rho\right)^2 \sin^2 \phi^\varphi + \left(\phi^\rho\right)^4 \right)} - 1 \right] \nonumber \\
&\, \left. + \lambda^\varphi \left[ - \frac{4\left(\phi^r\right)^2 \left(\phi^\rho\right)^2 g^{\mu\nu} \partial_\mu \phi^\varphi \partial_\nu \phi^\varphi}{\left( 1 + 2\left(\phi^\rho\right)^2 \sin^2 \phi^\varphi + \left(\phi^\rho\right)^4 \right)} - 1 \right] \right\}\, .
\end{align}
with four scalar fields $\phi^t$, $\phi^r$, $\phi^\rho$, and $\phi^\varphi$ and four Lagrange multiplier fields $\lambda^t$, $\lambda^r$, $\lambda^\rho$, and $\lambda^\varphi$, we find that the following black hole spacetime is a solution, 
\begin{align}
\label{Schg}
ds^2 = - \left( 1 - \frac{2M}{r} \right) dt^2 + \frac{dr^2}{1 - \frac{2M}{r}} + \frac{4r^2 \left( d\rho^2 + \rho^2 d\varphi^2 \right)}{1 + 2\rho^2 \sin^2 \varphi + \rho^4} \, .
\end{align}
Then we obtain a black hole solution where the horizon is not a sphere. 

Because the spacetime given by \eqref{Schg} is not asymptotically Minkowski spacetime, as another example, although we do not write the action explicitly as in \eqref{Eq. acg1ex}, we may consider the following $\Xi \left( r, \rho, \varphi \right)$ in the spacetime \eqref{SchgG}, 
\begin{align}
\label{asympXiex}
\Xi \left( r, \rho, \varphi \right) = \frac{4}{1 + 2\rho^2 \left( 1 - \frac{\cos^2 \varphi}{1 + \frac{r^2}{{r_0}^2}} \right) + \rho^4} \, .
\end{align}
Here $r_0$ is a constant. 
Then when $r\ll r_0$, $\Xi \left( r, \rho, \varphi \right)$ goes to $\Xi \left( \rho, \varphi \right)$ in \eqref{exXi1}, 
$\Xi \left( r, \rho, \varphi \right) \stackrel{r\ll r_0}{\longrightarrow} \frac{4}{1 + 2\rho^2 \sin^2 \varphi + \rho^4}$, 
and when $r\gg r_0$, $\Xi \left( r, \rho, \varphi \right)$ becomes $\Xi$ corresponding to the { unit} sphere in \eqref{S2mtrc3}, 
$\Xi \left( r, \rho, \varphi \right) \stackrel{r\gg r_0}{\longrightarrow} \Xi_0 \left( \rho, \varphi \right)  = \frac{4}{\left( 1 + \rho^2 \right)^2}$. 
Then the area $A(r)$ of the surface with a constant $r$ in \eqref{AreaG} is given by, 
\begin{align}
\label{AreaG}
A(r) = r^2 A^\mathrm{(2d)} (r) \, , \quad 
A^\mathrm{(2d)} (r) \equiv \int_0^\infty d\rho {\,  \rho} \int_0^{2\pi} d\varphi \frac{4}{1 + 2\rho^2 \left( 1 - \frac{\cos^2 \varphi}{1 + \frac{r^2}{{r_0}^2}}\right) + \rho^4} \, .
\end{align}
The area $A(r)$ is different from the area of the sphere $4\pi r^2$ for finite $r$ in general, but we find $A(r) \stackrel{r\to \infty}{\longrightarrow} 4\pi r^2$.

{
\subsection{Some exotic geometries}

We now consider some exotic geometries. 

\begin{enumerate}
\item A simple example is given by 
\begin{align}
\label{Snglrhrzn}
\e^{2\nu} = 1 - \frac{2M}{r} \, , \quad \e^{2\lambda} = 1\, , 
\end{align}
that is 
\begin{align}
\label{Snglrhrzn2}
ds^2 = - \left( 1 - \frac{2M}{r} \right) dt^2 + dr^2 + r^2 \Xi \left( \rho, \varphi \right) \left( d\rho^2 + \rho^2 d\varphi^2 \right) \, .
\end{align}
We should note that the surface at $r=2M$ is not a horizon but a naked curvature singularity appears there. 
\item The next example is 
\begin{align}
\label{Snglrhrzn2}
\e^{2\nu} = 1 - \frac{2M_1}{r} \, , \quad \e^{2\lambda} = \frac{1}{1 - \frac{2M_2}{r}} \, , 
\end{align}
The surface $r=2M_1$ has a curvature singularity when $M_1\neq M_2$. 
The surface $r=''M_2$ is not a horizon because the Killing vector $\xi^\mu = \left( 1,0,0,0 \right)$ is time-like there $\left.\xi^\mu\xi_\mu\right|_{r=2M_2} =-\left(1-\frac{M_1}{M_2}\right)<0$. 
If $M_2>M_1$, the geometry express the wormhole whose throat is at $r=2M_2$. 
If $M_2=M_1$, the geometry corresponds to the standard Schwarzschild black hole, although the horizon is not generally spherical. 
If $M_2<M_1$, the naked curvature singularity appears a naked singularity at $r=2M_1$. 
\item The last example is 
\begin{align}
\label{Snglrhrzn2}
\e^{2\nu} = \left(1 - \frac{2M_1}{r} \right) \left( 1 - \frac{2M_2}{r} \right) \, , \quad \e^{2\lambda} = \frac{1}{1 - \frac{2M_2}{r}} \, , 
\end{align}
In this geometry, $r=2M_2$ is a regular black hole horizon when $M_2>M_1>0$. 
The surface $r=2M_1$ corresponds to the space-like curvature singularity, and the signature of the metric changes there. 
The Hawking temperature is given by $T_\mathrm{H}=\frac{1}{8\pi M_2}\sqrt{1-\frac{M_1}{M_2}}$, which vanish when $M_2\to M_1$. 
In the limit of $M_2\to M_1$, the surface $r=2M_1=2M_2$ has a curvature singularity and therefore, the geometry is not an extremal black hole but a naked singularity. 
\end{enumerate}
}

\section{Thermodynamics}\label{SecIV}

We consider the thermodynamics of the black hole whose geometry is given by \eqref{SchgG}, where the spacetime is asymptotically Minkowski spacetime. 


First, we consider the temperature from the surface gravity~\cite{Bardeen:1973gs, Hawking:1974rv, Hawking:1975vcx, Gibbons:1976ue}. 
Because we are considering the static spacetime, the Killing vector $\xi^\mu$ is given as usual $\left(\xi^\mu\right)=\left(1,0,0,0\right)$. 
Then the surface gravity $\varkappa$ is given by 
\begin{align}
\label{srfcgrvty}
\varkappa^2 = - \left. \frac{1}{2} \left( \nabla_\mu \xi_\nu \right) \left( \nabla^\mu \xi^\nu \right) \right|_{r=2M}
= \left. \left( \e^{2\nu} \e^{-2\lambda} {\nu'}^2 \right) \right|_{r=2M} \, ,
\end{align}
that is, 
\begin{align}
\label{varkappa}
\varkappa=\frac{1}{4M}\, , 
\end{align}
which does not depend on the functional form of $\Xi \left( \rho, \varphi \right)$. 
Then the temperature $T$ becomes  
\begin{align}
\label{HT}
T=\frac{\varkappa}{2\pi} = \frac{1}{8\pi M}\, .
\end{align}
Eq.~\eqref{HT} is nothing but the standard Hawking temperature. 

We now consider the entropy $\mathcal{S}$. 
Because the spacetime is static and Einstein's gravity gives the gravity itself, we can apply Wald's formula~\cite{Wald:1993nt, Iyer:1994ys}. 
Then we find an expression similar to the standard Bekenstein-Hawking entropy~\cite{Bekenstein:1973ur, Hawking:1975vcx},  
\begin{align}
\label{entrpy}
\mathcal{S} = \frac{A}{4G}\, , \quad \kappa^2 = 8\pi G \, .
\end{align}
Here $A$ is the horizon { area} given by using \eqref{AreaG}, $A=A(r=2M) = (2M)^2 A^\mathrm{(2d)} (r=2M) = (2M)^2 \int_0^\infty d\rho \int_0^{2\pi} d\varphi \Xi \left( r=2M, \rho, \varphi \right) \rho$. 
We should note $A\neq 4\pi (2M)^2$ in general if $M$ is finite.  
Then the standard relation between the temperature and the entropy is modified: $\mathcal{S}\neq \frac{1}{{ 16} \pi G T^2}$. 

If the difference between $\Xi_0 \left( \rho, \varphi \right)$ in \eqref{S2mtrc3} and $\Xi \left( r, \rho, \varphi \right) $ in \eqref{SchgG} is $\mathcal{O}\left( r^{-2} \right)$ as in \eqref{asympXiex}, 
\begin{align}
\label{df}
\Xi_0 \left( \rho, \varphi \right) - \Xi \left( r, \rho, \varphi \right) = \mathcal{O}\left( r^{-2} \right) \, ,
\end{align}
the ADM mass is given by $M$ because the spacetime is asymptotically Minkowski spacetime.  
We may identify the thermodynamic energy $E$ by 
\begin{align}
\label{thrmE}
E=\frac{M}{G}\, .
\end{align}
Then we find an apparent violation of the first law of thermodynamics in general, 
\begin{align}
\label{1stth}
dE - Td\mathcal{S} 
=&\, \frac{dM}{G} - \frac{dM}{4\pi G} \left( A^\mathrm{(2d)} (r=2M) + M \left. {A^\mathrm{(2d)}}' (r)\right|_{r=2M}\right) \neq 0\, .
\end{align}
One reason could be that the scalar hair contributes to the ADM mass $M$ as observed in \cite{Nojiri:2020blr}, or there could be a contribution of thermodynamic work by scalar fields as discussed in \cite{Gibbons:1996af}. 
The first law is not violated when $A^\mathrm{(2d)}=4{ \pi}$ as in the Schwarzschild geometry. 
{ (Or in more general, when $A^{(2d)} \left( r_\mathrm{h} \right) = 4\pi + C/{r_\mathrm{h}}^2$ with the horizon radius $r_\mathrm{h}$, Eq.~\eqref{1stth} vanishes.)} 
However, the horizon need not be a sphere; its shape may change with $r$ while keeping $A^\mathrm{(2d)}=4{ \pi}$. 
{ 
If the first law is broken, it is natural to assume that the scalar fields have some charge $Q_\phi$ and a potential $V_\phi$ conjugate to it, giving a contribution like $V_\phi dQ_\phi$, but we have not found such a charge. 
This could be one of the future works. 
Anyway, there is a cloud of the scalar fields outside the horizon.
}

Even if $A^\mathrm{(2d)}=4{ \pi}$, the radiation still depends on angle because the geometry is not spherically symmetric. 
{ As a conjecture, the greybody factor could also become} complicated because the angular momentum of the radiation is not conserved. 
The greybody factor~{ \cite{Hawking:1975vcx, Page:1976df, Unruh:1976fm}} can be calculated in future work.  
Especially in the case where the geometry is not spherically symmetric, Ref.~\cite{Higuchi:2001si} could help with work related to the greybody factor. 

The Riemannian Penrose inequality~\cite{Penrose:1973um} (see \cite{Bray:2003ns} for a review and related papers are referred there) gives some constraints on the temperature and the entropy, 
Originally, based on the cosmic censorship conjecture, the inequality is given by~\cite{Penrose:1973um}
\begin{align}
\label{RPI}
M \geq \sqrt{\frac{A}{16\pi}}\, .
\end{align}
Here we choose $G=1$ and $A$ is assumed to be the area of a minimal closed surface, which is the boundary. 
For a more exact statement, see \cite{Bray:2003ns}. 
This inequality is proved for the case of a general connected and asymptotically flat three-dimensional Riemannian manifold, which is the time-slice of the four-dimensional spacetime (see the papers referred to in \cite{Bray:2003ns}) without assuming any symmetry like spherical symmetry or axial symmetry. 
Because the entropy is given by \eqref{entrpy}, we obtain the following constraint, 
\begin{align}
\label{constent}
\mathcal{S} \leq \frac{4\pi M^2}{G}\, .
\end{align}
The equality in \eqref{constent} is given for the standard Schwarzschild black hole. 
Therefore, { usually} the entropy for the black hole with a horizon of the general shape must be equal to or smaller than the entropy of the Schwarzschild black hole with the same ADM mass. 

{
We should note, however,  $A^\mathrm{(2d)}$ can be larger than $4{ \pi}$, $A^\mathrm{(2d)}>4{ \pi}$ in general.  
The assumptions of the Riemannian Penrose inequality are given as
\begin{enumerate}
\item\label{c1} The three-dimensional Riemannian manifold is asymptotically flat.
\item\label{c2} The scalar curvature of the spatial metric is nonnegative everywhere in the exterior region. 
\item\label{c3} There exists a closed outermost minimal surface $\mathcal{S}$, with no other closed minimal surface lying outside it.
\item\label{c4} The exterior region bounded by $\mathcal{S}$ is smooth and complete as a Riemannian manifold with boundary.
\end{enumerate}
If $A^\mathrm{(2d)}>4{ \pi}$, some of the above assumptions must be violated. 
We assume the spacetime given by \eqref{SchgG}. 
Because the spacetime is static, we find that the spatial extrinsic curvature vanishes, $K_{ij}=0$. 
The assumption~\ref{c1} can be satisfied if we require \eqref{asymptXi} in $\mathcal{O}\left( r^{-2} \right)$. 
The mean curvature $\mathcal{H}$ of the two-dimensional surface with a constant $r$ is now given by 
\begin{align}
\label{mcrvtr}
\mathcal{H} = \sqrt{ 1 - \frac{2M}{r}} \left( \frac{2}{r} + \frac{\partial_r \Xi \left( r, \rho, \varphi \right)}{\Xi \left( r, \rho, \varphi \right)} \right) \, ,
\end{align}
which vanishes on the horizon $r=2M$. 
Furthermore we can choose $\Xi \left( r, \rho, \varphi \right)$ so that $\frac{2}{r} + \frac{\partial_r \Xi \left( r, \rho, \varphi \right)}{\Xi \left( r, \rho, \varphi \right)} >0$. 
Then the surface with constant $r$ is strictly mean-convex outside the horizon, and assumption~\ref{c3} holds. 
Assumption~\ref {c4} is clearly satisfied. 
Therefore, assumption~\ref{c2} must be violated if the Riemannian Penrose inequality is violated, that is, the scalar curvature $R^{(3)}$ of the spatial metric must be negative. 
We now denote the energy density of four scalar fields by $\rho_\phi$. 
Then theHamiltonian constraint gives $R^{(3)}+K^2 - K_{ij} K^{ij} = 2 \kappa^2 \rho_\phi$. 
Because $K_{ij}=0$, we find $R^{(3) = 2 \kappa^2 \rho_\phi}$ and therefore the the energy density of four scalar fields $\rho_\phi$ must be negative. 
As we discussed, this does not always mean the existence of ghosts. 
}

\section{Summary and Discussions}\label{SecV}

In this paper, we have used the formulation of reconstruction so that we have constructed models that generate a black hole geometry with scalar hair and a horizon that has a general shape. 
The shape of the horizon has been assumed to be topologically homeomorphic to the two-dimensional sphere. 
By using the formulation of reconstruction, we can systematically construct a model, one of whose solutions is a given or assumed geometry. 

The thermodynamics of the obtained black hole geometry has also been investigated for the case that the spacetime is asymptotically Minkowski spacetime and static, although the horizon has a general shape. 
It has been found that the temperature of the black hole is obtained from the surface gravity as usual, and the entropy is proportional to the area of the black hole horizon as in the Bekenstein-Hawking entropy.  
We should note that the area in the expression of the obtained entropy differs from that in spherically symmetric black holes, of course, which modifies the relation between the temperature and the entropy. 
Although the ADM may be identified with the thermodynamic energy, the first law of thermodynamics is violated, at least apparently.
This could be due to the contributions from the scalar hair, or the contribution of thermodynamic work by scalar fields. 
The condition that the first law is not violated has been found. 
Even in the case that the first law is kept, the Hawking radiation and the greybody factor could not be spherically symmetric, but they depend on the angle, and by investigating the radiation, we may distinguish the black hole with the deformed horizon from the standard black hole, the Schwarzschild one. 

We may also consider more general geometries, like the dynamical black holes as in \cite{Nojiri:2020blr}, but for non-spherically symmetric cases or geometries including wormholes~\cite{Elizalde:2023rds, Katsuragawa:2025zcy}{.}

{ 
There remains an important problem. 
If we consider the black hole spacetime, the parameters like mass $M$, etc. are included in the action \eqref{Eq. acg2} and \eqref{Eq. acg3}. 
Therefore, the characterizations of hair might not have physical meaning. 
This problem was discussed in \cite{Nojiri:2017kex} for the black holes coupled with non-linear electrodynamics. 
The prescription proposed in \cite{Nojiri:2017kex} is to replace the mass $M$ with a scalar field $\Phi$ in the action \eqref{Eq. acg2} and \eqref{Eq. acg3} and add the following term to the Lagrangian density, 
\begin{align}
\label{HPhi}
\mathcal{L}_{H\Phi} = H^\mu \partial \Phi \, .
\end{align}
Here $H^\mu$ is a vector field. By the variation with respect to $H^\mu$, we obtain the following equation, 
\begin{align}
\label{Phieq}
0 = \partial_\mu \Phi\, .
\end{align}
Therefore, $\Phi$ becomes a constant, whose value could be dynamically determined, and the mass $M$ appears as a constant of integration. 
Due to Eq.~\eqref{Phieq}, the energy-momentum tensor coming from the Lagrangian density~\eqref{HPhi} vanishes and does not contribute to the geometry. 
Although the energy-momentum tensor vanishes, the problem of ghosts or any other stability is not so clear for the Lagrangian density~\eqref{HPhi}. 

Another prescription is to use the Becchi-Rouet-Stora (BRS) symmetry as in \cite{Nojiri:2016mlb, Mori:2017dhe}. 
In the prescription, instead of \eqref{HPhi}, we use the following Lagrangian density, 
\begin{align}
\label{BRS}
\mathcal{L}_\mathrm{BRS} = \partial_\mu \Theta \partial^\mu \Phi - \partial_\mu b \partial^\mu c \, .
\end{align}
Here $\Theta$ is another scalar field and $b$ and $c$ are also scalar fields, but they are fermionic fields, as in ghosts and anti-ghosts in the BRS formalism of the gauge theory. 
The variation with respect to $\Theta$ gives the following equation, 
\begin{align}
\label{Phieq2}
0 = \Box \Phi \, .
\end{align}
Therefore $\Phi=M$ with a constant $M$ is a solution of \eqref{Phieq2}, and therefore the mass $M$ appears as a constant of integration, again. 
The Lagrangian density \eqref{BRS} induces ghosts, but the Lagrangian density \eqref{BRS} is invariant under the following BRS charge, 
\begin{align}
\label{BRStrnsf}
\delta \Phi = \delta c = 0\, , \quad \delta \Theta = \epsilon c\, , \quad \delta b = \epsilon \Phi\, .
\end{align}
If we define the physical states as the states invariant under the BRS transformation~\eqref{BRStrnsf}, the ghost states can be consistently eliminated as in the gauge theory. 
The origin of the BRS symmetry from the gauge symmetry has been discussed in \cite{Mori:2017dhe}. 
Then anyway, we can consider a model where the black hole mass $M$ appears as a constant of integration and $M$ is not a parameter included in the action from the first. 
}

\section*{Acknowledgments}

SDO acknowledges support from the Arrakihs mission through grant
number PID2025-168567OB-C62 of the Spanish Ministerio de Ciencia,
Innovaci\'{o}n y Universidades.



\end{document}